\documentclass[conference,onecolumn]{IEEEtran}
\IEEEoverridecommandlockouts
\usepackage{siunitx}
\usepackage[acronym]{glossaries}
\usepackage[sorting=none]{biblatex}
\usepackage{ifthen}
\usepackage{amsmath,amssymb,amsfonts}
\usepackage{algorithmic}
\usepackage{graphicx}
\usepackage[T1]{fontenc}
\usepackage{textcomp}
\usepackage{xcolor}
\usepackage{todonotes}
\usepackage{colortbl}
\usepackage{ragged2e}
\usepackage{tabularx}
\usepackage[bookmarks=false,hidelinks=true]{hyperref}
\usepackage{comment}
\usepackage{booktabs}
\usepackage{multirow}
\usepackage{dirtytalk}
\usepackage{tikz}
\usetikzlibrary{shapes.geometric, arrows, positioning}
\usepackage{circuitikz}
\usepackage{svg}
\usepackage{pgfplots}
\usepgfplotslibrary{fillbetween}
\pgfplotsset{width=10cm,compat=1.9}
\usepackage[most]{tcolorbox}
\usepackage{enumitem}
\usepackage{caption}
\usepackage{listings}
\usepackage{float}
\definecolor{codebg}{rgb}{0.97,0.97,0.97}
\definecolor{codeframe}{rgb}{0.8,0.8,0.8}
\definecolor{commentgreen}{rgb}{0.0,0.5,0.0}
\definecolor{keywordblue}{rgb}{0.1,0.1,0.7}
\definecolor{stringred}{rgb}{0.7,0.1,0.1}
\usepackage{changepage} 

\usepackage{booktabs} \usepackage{tabularx} \usepackage{array} \newcolumntype{Y}{>{\raggedright\arraybackslash}X}

\definecolor{ForestGreen}{RGB}{34,150,34}

\newboolean{blindreview}
\setboolean{blindreview}{false}
\DeclareRobustCommand{\IEEEauthorrefmark}[1]{\smash{\textsuperscript{\footnotesize #1}}}
\newacronym{SoC}{SoC}{System-on-Chip}
\newacronym{CWEs}{CWEs}{Common Weakness Enumerations}
\newacronym{CWE}{CWE}{Common Weakness Enumeration}
\newacronym{CVEs}{CVEs}{Common Vulnerability Enumerations}
\newacronym{CVE}{CVE}{Common Vulnerability Enumeration}
\newacronym{AI}{AI}{Artificial Intelligence}
\newacronym{ML}{ML}{Machine Learning}
\newacronym{LLMs}{LLMs}{Large Language Models}
\newacronym{LLM}{LLM}{Large Language Model}
\newacronym{ASIC}{ASIC}{Application Specific Integrated Circuit}
\newacronym{DUV}{DUV}{Design Under Verification}
\newacronym{CEX}{CEX}{Counter Example}
\newacronym{CEXs}{CEXs}{Counter Examples}
\newacronym{DOS}{DOS}{Denial of Service}
\newacronym{FSM}{FSM}{Finite State Machine}
\newacronym{FSMs}{FSMs}{Finite State Machines}
\newacronym{SEU}{SEU}{Single Event Upset}
\newacronym{SEUs}{SEUs}{Single Event Upsets}
\newacronym{RTL}{RTL}{Register Transfer Level}
\newacronym{IP}{IP}{Intellectual Property}
\newacronym{NLP}{NLP}{Natural Language Processing}
\newacronym{HDL}{HDL}{Hardware Description Language}
\newacronym{GPT}{GPT}{Generative Pre-trained Transformer}
\newacronym{PPA}{PPA}{Power, Performance and Area}
\newacronym{SVA}{SVA}{SystemVerilog Assertion}
\newacronym{SVAs}{SVAs}{SystemVerilog Assertions}
\newacronym{FV}{FV}{Formal Verification}
\newacronym{CSV}{CSV}{Comma-Separated Values}
\newacronym{RQ}{RQ}{Research Question}
\newacronym{RQs}{RQs}{Research Questions}
\newacronym{GenAI}{GenAI}{Generative AI}
\newacronym{UVM}{UVM}{Universal Verification Methodology}
\newacronym{ADHD}{ADHD}{Attention Deficit Hyperactivity Disorder}
\newacronym{LRM}{LRM}{Language Reference Manual}
\newacronym{PoC}{PoC}{Proof of Concept}
\newacronym{VCD}{VCD}{Value Change Dump}
\newacronym{DFT}{DFT}{Design For Test}
\newacronym{MBIST}{MBIST}{Memory Built-In Self-Test}
\newacronym{UVC}{UVC}{UVM Verification Component}

\begin{document}

% ~~~~~~~~~~~~~~~~~~~~~~~~~~~~~~~~~~~~~~~~~~~~~~~~~~~~~~~~~~~~~~~~~~~~~~~~
% SystemVerilog setup for listings
% ~~~~~~~~~~~~~~~~~~~~~~~~~~~~~~~~~~~~~~~~~~~~~~~~~~~~~~~~~~~~~~~~~~~~~~~~
\lstset{
    language=Verilog,
    morekeywords={
        class, endclass, extends, virtual,
        function, endfunction, task, endtask,
        rand, randc, constraint,
        logic, bit, byte, int,
        interface, modport,
        package, endpackage,
        import, export,
        typedef, struct, union,
        covergroup, coverpoint,
        sequence, endsequence,
        property, endproperty,
        assert
    },
    backgroundcolor=\color{codebg},
    basicstyle=\ttfamily\small,
    keywordstyle=\color{keywordblue}\bfseries,
    commentstyle=\color{commentgreen}\itshape,
    stringstyle=\color{stringred},
    numbers=left,
    numberstyle=\tiny\color{gray},
    stepnumber=1,
    numbersep=8pt,
    frame=single,
    rulecolor=\color{codeframe},
    framerule=0.5pt,
    framesep=6pt,
    breaklines=true,
    breakatwhitespace=true,
    tabsize=2,
    showstringspaces=false,
    xleftmargin=1.5em,
    xrightmargin=0.5em,
    columns=fullflexible,
    keepspaces=true,
    upquote=true
}

\lstdefinelanguage{Verilog}{morekeywords={accept_on,alias,always,always_comb,always_ff,always_latch,and,assert,assign,assume,automatic,before,begin,bind,bins,binsof,bit,break,buf,bufif0,bufif1,byte,case,casex,casez,cell,chandle,checker,class,clocking,cmos,config,const,constraint,context,continue,cover,covergroup,coverpoint,cross,deassign,default,defparam,design,disable,dist,do,edge,else,end,endcase,endchecker,endclass,endclocking,endconfig,endfunction,endgenerate,endgroup,endinterface,endmodule,endpackage,endprimitive,endprogram,endproperty,endspecify,endsequence,endtable,endtask,enum,event,eventually,expect,export,extends,extern,final,first_match,for,force,foreach,forever,fork,forkjoin,function,generate,genvar,global,highz0,highz1,if,iff,ifnone,ignore_bins,illegal_bins,implements,implies,import,incdir,include,initial,inout,input,inside,instance,int,integer,interconnect,interface,intersect,join,join_any,join_none,large,let,liblist,library,local,localparam,logic,longint,macromodule,matches,medium,modport,module,nand,negedge,nettype,new,nexttime,nmos,nor,noshowcancelled,not,notif0,notif1,null,or,output,package,packed,parameter,pmos,posedge,primitive,priority,program,property,protected,pull0,pull1,pulldown,pullup,pulsestyle_ondetect,pulsestyle_onevent,pure,rand,randc,randcase,randsequence,rcmos,real,realtime,ref,reg,reject_on,release,repeat,restrict,return,rnmos,rpmos,rtran,rtranif0,rtranif1,s_always,s_eventually,s_nexttime,s_until,s_until_with,scalared,sequence,shortint,shortreal,showcancelled,signed,small,soft,solve,specify,specparam,static,string,strong,strong0,strong1,struct,super,supply0,supply1,sync_accept_on,sync_reject_on,table,tagged,task,this,throughout,time,timeprecision,timeunit,tran,tranif0,tranif1,tri,tri0,tri1,triand,trior,trireg,type,typedef,union,unique,unique0,unsigned,until,until_with,untyped,use,uwire,var,vectored,virtual,void,wait,wait_order,wand,weak,weak0,weak1,while,wildcard,wire,with,within,wor,xnor,xor,`uvm_create, `uvm_rand_send_with},morecomment=[l]{//}}

\title{Bridging UVM and Tessent: An Automated Co‑Verification Framework for MBIST Designs}
%%%%%%%%%%%%%%%%%%%%%%%%%%%%%%%%%%%%%%%%%%%%%%%%%%%%%%%%%%%%%%%%%%%%%%%%%%%%%%%%%%%%%%%%
%%%%% Authors
%%%%%%%%%%%%%%%%%%%%%%%%%%%%%%%%%%%%%%%%%%%%%%%%%%%%%%%%%%%%%%%%%%%%%%%%%%%%%%%%%%%%%%%%
\ifthenelse{\boolean{blindreview}}{}{
    \author{
        \IEEEauthorblockN{
            Do Ngoc Tiep\IEEEauthorrefmark{1*},
            Cao Ngoc Thanh Do\IEEEauthorrefmark{1*},
            Luu Danh Minh\IEEEauthorrefmark{1},
            Baby Manu\IEEEauthorrefmark{2},
            Dr. Grinschgl Johannes\IEEEauthorrefmark{3} 
        }
        \IEEEauthorblockA{
            \IEEEauthorrefmark{1}Infineon Technologies Vietnam Company Ltd., Hanoi, Vietnam\\
            \IEEEauthorrefmark{2}Infineon Technologies AG, Munich, Germany\\
            \IEEEauthorrefmark{3}Infineon Technologies Austria AG, Graz, Austria\\
        }
        \IEEEauthorblockA{
            \textit{E-mail: NgocTiep.Do@infineon.com, ThanhDo.CaoNgoc@infineon.com, DanhMinh.Luu@infineon.com}\\
            \textit{Manu.Baby@infineon.com, Johannes.Grinschgl@infineon.com}
        }
    }
}
%%%%%%%%%%%%%%%%%%%%%%%%%%%%%%%%%%%%%%%%%%%%%%%%%%%%%%%%%%%%%%%%%%%%%%%%%%%%%%%%%%%%%%%%
\maketitle 
\vspace{-0.35cm} 
\begin{abstract}
%\maketitle
%\vspace{0.2cm}
%\begin{center}
%{\textit{Dedication}} \\[0.1cm]
%\textit{To ...}
%\end{center}
%\vspace{0.15cm}
%\begin{abstract}

\textbf{\gls{MBIST} is a widely adopted design-for-test solution for embedded memories in modern SoCs, and tools such as Tessent MemoryBIST automate its insertion and initial verification. After insertion, the resulting MBIST-inserted design (MBIST IP) is typically verified using a Tessent MemoryBIST-generated testbench (Tessent-generated testbench) before handoff to subsystem and SoC teams. However, this default flow relies mainly on end-of-test pass/fail results and does not provide clear evidence that all targeted memories, algorithms, and configuration scenarios have been exercised as intended. As a result, issues may remain hidden until later integration stages, where debug effort and rework cost are significantly higher. To address this gap, this paper presents an automated co-verification framework that bridges Tessent-generated testbenches with a reusable UVM environment, enabling shift-left verification at the MBIST IP level immediately after Design-for-Test (DFT) insertion. The framework adopts a dual-top architecture: one top reuses Tessent-generated stimulus, while the other hosts a passive UVM environment for independent cycle-accurate checking and functional coverage collection. In addition, a configuration-driven hierarchy further enables efficient scaling across MBIST IPs of different sizes and structural complexities.}

\end{abstract}


\section{Introduction} \label{intro}

Embedded memories constitute a significant portion of modern SoCs and strongly influence manufacturing yield, test cost, and product reliability~\cite{jidin2021_review}. As technology nodes continue to scale, increasingly complex memory fault behaviors have made MBIST a widely adopted DFT solution for embedded memory test. MBIST integrates on-chip control logic that executes dedicated memory test algorithms at speed, applies the required access sequences, and evaluates responses to efficiently detect memory faults~\cite{kaushal2014_mbist_verification}. Among industrial solutions, Tessent MemoryBIST~\cite{siemens_memorybist_fs} automates the insertion of on-chip MBIST logic and generates a simulation testbench that applies stimulus to the MBIST IP and primarily reports an aggregate end-of-test pass/fail result. The MBIST IP is first verified using this Tessent-generated testbench before being handed off to subsystem or SoC teams for integration. However, an end-of-test pass/fail result alone does not demonstrate that all memories, algorithms, and relevant operating conditions have been exercised as intended. As a result, configuration issues and coverage gaps may remain hidden even when the testbench reports a pass. These issues are often discovered only during subsystem or SoC integration, where debug effort and rework cost are highest. 

Prior work has addressed a related aspect of this problem by introducing independent, step-by-step verification of user-defined MBIST algorithms~\cite{7348515}. However, a dedicated solution for reusable and scalable verification of the complete MBIST IP is still lacking.

To address this gap, this paper presents an automated co-verification framework that bridges the Tessent-generated testbench and a reusable passive UVM environment, realized as a verification IP (VIP). The framework enables a shift-left verification strategy by performing IP-level verification after DFT insertion. The key contributions of this work are as follows:

\begin{itemize}
    \item \textbf{Dual-top architecture for co-verification:} A dual-top architecture that reuses the Tessent-generated testbench in one top and synchronizes it with a passive UVM VIP in a second top, enabling per-memory observability, cycle-accurate checking, and functional coverage collection.

    \item \textbf{Configuration-driven VIP for Scalability:} A configuration-driven VIP that scales from small MBIST IPs with 5 to 10 memories to large MBIST IPs with hundreds of memories by deriving the verification topology from a centralized configuration object, minimizing manual environment adaptation across projects.

    \item \textbf{Automated deployment for practical reuse:} A configuration-driven VIP alone does not guarantee practical reuse if users must still manually maintain large configuration sets. To address this, the proposed framework introduces an automated deployment flow that extracts configuration data from Tessent collateral, together with user-provided inputs, to populate the centralized configuration object and simulation setup files. This enables deployment to new MBIST designs with minimal manual effort and supports efficient reuse across projects.
\end{itemize}

\newpage 

\section{Problem Statement and Framework Requirements} \label{problem_formulation}
This section presents the key verification gaps in the current Tessent MemoryBIST verification flow for MBIST IP and the resulting requirements for the proposed framework.

\subsection{Lack of Independent Verification}
\label{subsec:four_eyes}

\begin{figure}[H]
    \centering
    \includegraphics[width=0.8\linewidth]{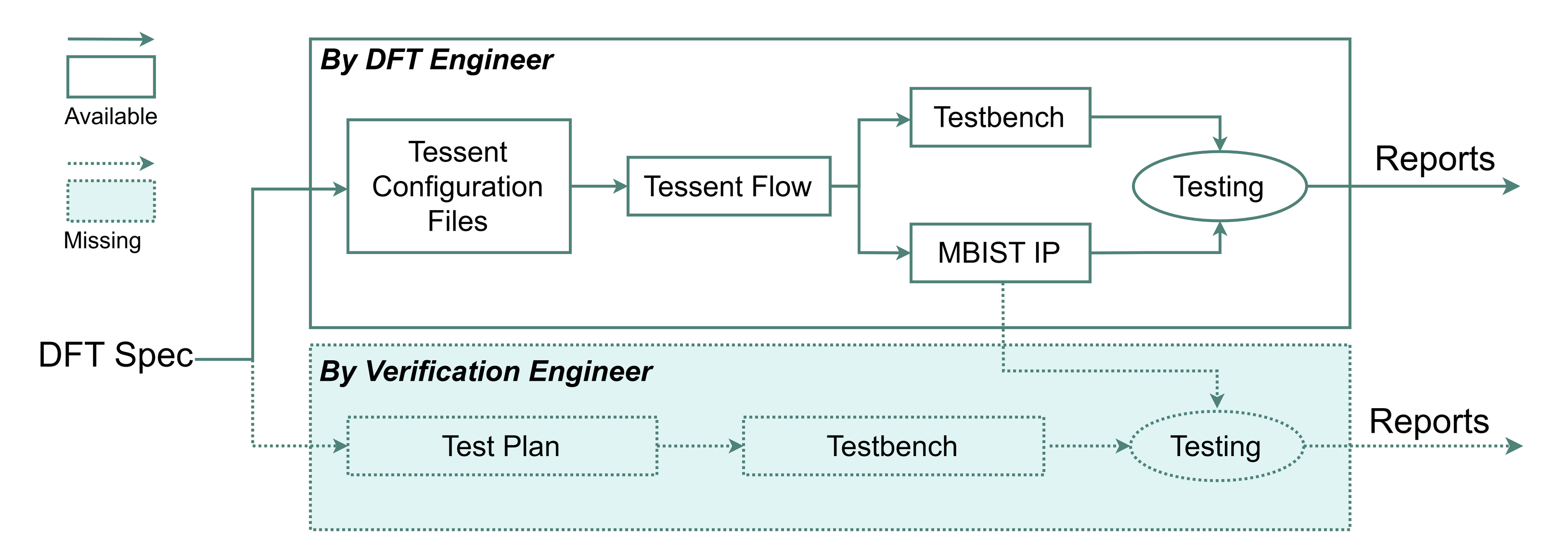}
    \caption{Lack of Independent Verification in the Default Tessent Verification Flow}
    \label{fig:four_eyes_uvm_overview}
\end{figure}

Tessent MemoryBIST~\cite{siemens_memorybist_fs} provides an automated flow to generate both the MBIST IP and its associated testbench from a DFT specification, as illustrated in Fig.~\ref{fig:four_eyes_uvm_overview}. Based on this specification, the DFT engineer prepares a set of Tessent configuration files that capture key information such as the MBIST IP topology, the number of controllers and memories, the mapping of memories to controllers, memory types and characteristics, the selected MBIST algorithms, and the clock frequency for test execution. 

From these configuration files, the flow generates both the MBIST IP and the corresponding testbench. The MBIST IP implements the controller-and-memory architecture for algorithm execution and produces end-of-algorithm done/pass/fail signals, while the testbench generates the corresponding stimulus to activate the controllers, drive the configured algorithms, and monitor the status signals to determine the simulation outcome. 

In this way, the MBIST IP and the testbench represent two parallel realizations of the same DFT intent: one as hardware logic and the other as verification stimulus and result checking. However, because both artifacts are derived from the same manually prepared configuration files, the flow lacks an independent verification mechanism. As a result, specification or configuration errors can propagate consistently into both artifacts, allowing the verification flow to report a pass result even when the intended configuration is incorrect.

\subsection{Lack of Cycle-Accurate Verification}
\label{subsec:Cycle_Accurate}

\begin{figure}[H]
    \centering
    \includegraphics[width=0.8\linewidth]{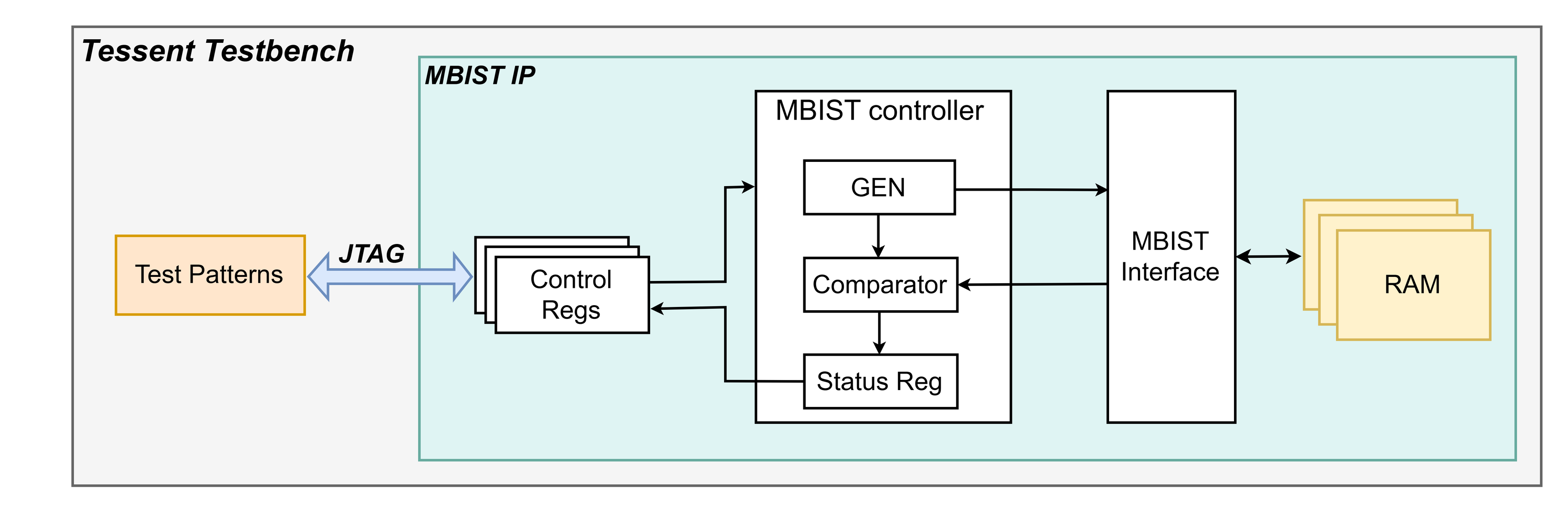}
    \caption{MBIST IP Architecture and Testbench Interaction Overview}
    \label{fig:mbist_ip_architecture_and_testbench_interaction_overview}
\end{figure}

In addition to the lack of independent verification, the Tessent MBIST flow exhibits another critical limitation in verification correctness. To provide clearer insight into this issue, it is necessary to examine the MBIST IP architecture and understand how the Tessent testbench interacts with the IP.

As illustrated in Fig.~\ref{fig:mbist_ip_architecture_and_testbench_interaction_overview}, the Tessent MBIST simulation flow operates by driving the MBIST IP through a JTAG-based testbench. Test patterns generated within the testbench are applied via the JTAG interface to program the control registers of the MBIST IP, thereby configuring the execution of the selected test algorithms. Once the configuration is complete, the testbench triggers MBIST operation by writing to a control register to assert the start signal. Upon this trigger, the MBIST controller generates the required memory access sequences through its internal pattern generator (GEN) and applies them to the memory under test via the MBIST interface. The data returned from the memory is checked internally by the embedded comparator, and the results are accumulated in the status register, which produces the final algorithm-level done/pass/fail signals.

During simulation, the testbench monitors these status signals through the JTAG interface to determine the test outcome. In this flow, all test stimulus is applied indirectly through register programming, while internal algorithm execution remains encapsulated within the MBIST IP, without cycle-accurate visibility to the testbench. Consequently, if the embedded comparator is faulty or if errors exist in the data propagation path, the testbench may report a false pass result at the end of simulation.

\subsection{Lack of Functional Coverage Evidence for Verification Completeness}
\label{subsec:passfail_coverage_gap}

In a traditional verification flow, functional coverage reporting is essential for assessing verification quality and completeness. Without a coverage report, it is difficult to determine whether the design has been thoroughly verified. However, the Tessent-generated testbench provides only limited visibility into the stimuli exercised during MBIST execution. It does not show which memories, controllers, MBIST algorithms, or configuration modes have been exercised, nor whether key memory characteristics have been comprehensively covered. This lack of granular coverage information creates a gap between execution completion and verification completeness, allowing untested or partially tested elements to remain undetected despite a passing result.

\subsection{Requirements for a Scalable and Automated Verification Framework}
\label{subsec:requiremnet_auto}

To address the limitations in independent verification, correctness, and completeness, a dedicated verification framework is required to support the Tessent testbench. However, practical deployment is challenging, as each MBIST IP instance varies in complexity (e.g., number of controllers, memories, and configuration settings), making it costly to rebuild an independent verification environment from scratch.

This high effort creates a barrier to adoption, as the return on investment (ROI) is difficult to justify for each project. Therefore, the framework must not only improve verification rigor but also be scalable across different MBIST configurations and highly automated to minimize setup effort and enable efficient reuse.

\section{Proposed Solution} \label{proposed_solution}

To address the key verification gaps identified in the existing Tessent MemoryBIST flow, we propose an automated co-verification framework for MBIST IP. The framework is also designed to satisfy the architectural requirements of scalability and automation. For clarity, this section presents the framework development flow in three progressive stages, with each of the following subsections describing one stage in detail. 

\subsection{Dual-top Architecture for Co-Verification}

\begin{figure}[H]
    \centering
    \includegraphics[width=0.8\linewidth]{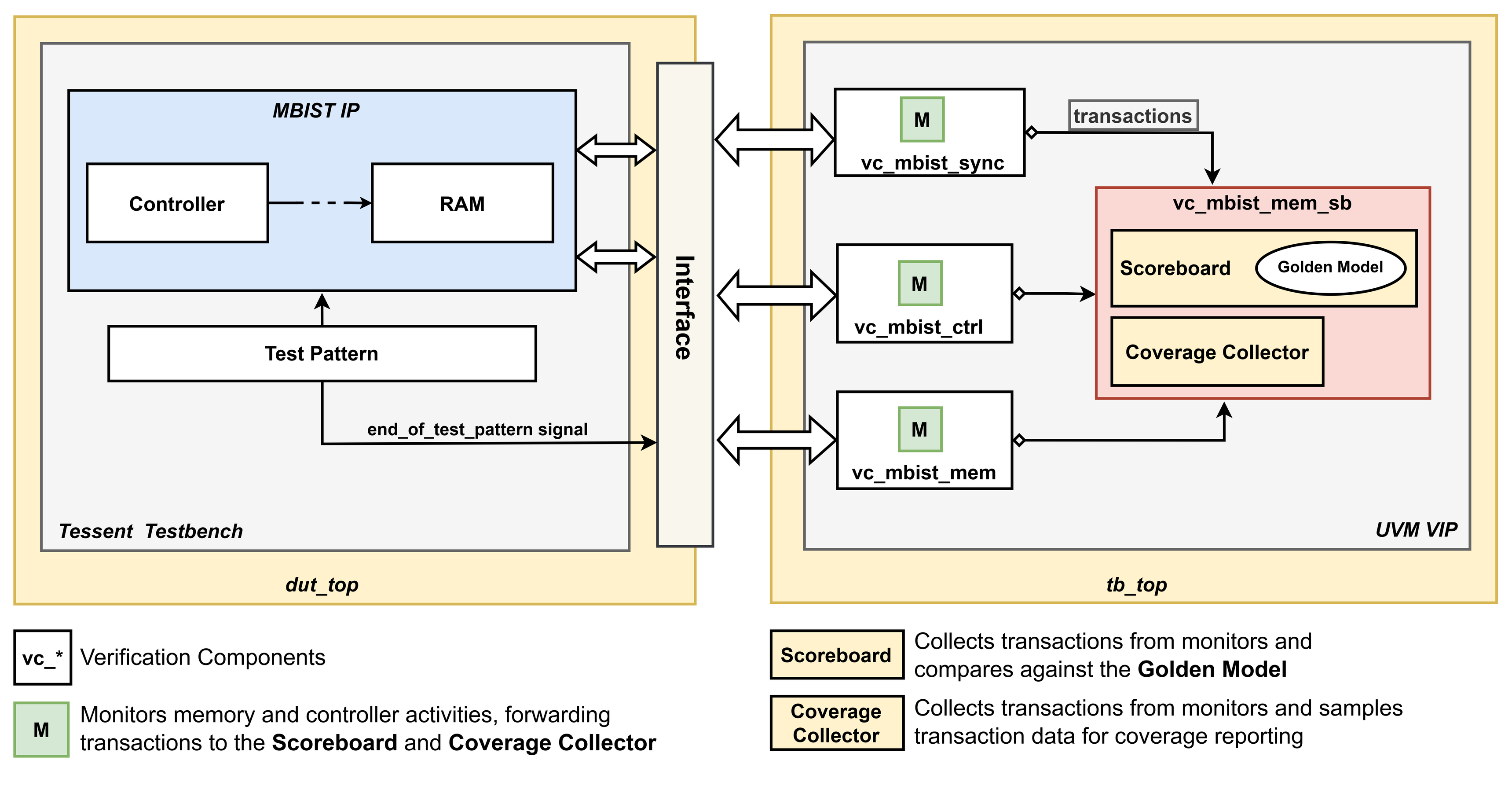}
    \caption{Dual-Top Architecture for Tessent MemoryBIST and UVM Co-Verification}
    \label{fig:two_top}
\end{figure} 

The proposed framework adopts a dual-top architecture that is compiled into a single simulation, as illustrated in Fig.~\ref{fig:two_top}. The first top-level module is \texttt{dut\_top}, while the second is \texttt{tb\_top}. 

We first consider the \texttt{dut\_top}. Rather than being a fixed instantiation, \texttt{dut\_top} is designed as a plug-and-play wrapper that enables flexible integration of Tessent MBIST-generated testbenches. This wrapper encapsulates the Tessent testbench, which contains both the MBIST IP and the corresponding test pattern. In the Tessent flow, each test pattern typically corresponds to a specific sequence of algorithms executed on the MBIST IP, and a separate testbench is usually generated for each pattern. 

Given this one-pattern-per-testbench generation model, the verification framework must support efficient switching between different Tessent wrappers without modifying the surrounding integration code. To achieve this, \texttt{dut\_top} uses compile-time macros (\texttt{`define}/\texttt{`ifdef}) to conditionally select the appropriate Tessent testbench wrapper. This mechanism abstracts wrapper selection through macro aliasing, allowing users to switch between test patterns without changing the \texttt{dut\_top} source code. As shown in Listing~\ref{lst:hdl_top_wrapper}, the target Tessent wrapper is resolved during compilation through preprocessor directives, thereby preserving a non-intrusive, plug-and-play verification flow. 

As a result, the verification environment becomes highly modular and scalable, allowing seamless reuse across multiple Tessent testbenches. This approach avoids direct modification of the generated Tessent code, which is critical for maintaining flow compatibility.

\begin{lstlisting}[caption={Top-level HDL wrapper with Tessent Testbench selection},  label={lst:hdl_top_wrapper}, captionpos=b]
module dut_top;
  `ifdef HARD_ALGORITHM_TEST
     `define TESSENT_TESTBENCH tessent_hard_algorithm_test_pattern
  `elsif SOFT_ALGORITHM_TEST
     `define TESSENT_TESTBENCH tessent_soft_algorithm_test_pattern
  `endif
  `TESSENT_TESTBENCH #() tessent_testbench();
endmodule
\end{lstlisting}

While this integration method improves flexibility, it introduces a key challenge: synchronization between the Tessent-generated testbench and the UVM-based verification environment. This challenge is addressed through a runtime synchronization mechanism based on an \textit{end-of-test-pattern (EOT)} signal driven by the Tessent wrapper. 

Specifically, the UVM base test raises an objection at the start of the \texttt{run\_phase} and releases it only after detecting the assertion of the EOT signal. This event-driven synchronization scheme establishes a deterministic handshake between the UVM phasing mechanism and the externally controlled Tessent execution flow. As a result, UVM phase completion is naturally aligned with the actual completion of the Tessent test sequence, without requiring intrusive control logic or modifications to the Tessent infrastructure. An example of this synchronization mechanism is shown in Listing~\ref{lst:sync_two_top}, where the test monitors the EOT signal via a virtual interface and terminates execution accordingly.

\begin{lstlisting}[caption={Synchronization between Tessent and UVM VIP},  label={lst:sync_two_top}, captionpos=b]
class tb_mbist_test_base_test extends uvm_test;

  virtual vc_mbist_sync_if mbist_sync_vif;  //Only to observe end_of_test_pattern signal 
  virtual task run_phase(uvm_phase phase);
    phase.raise_objection(this, "tb_mbist_test_base_test");
    @(posedge  mbist_sync_vif.end_of_test_pattern);
    `uvm_info(get_type_name(), "Test run completed.", UVM_LOW)
    phase.drop_objection(this, "tb_mbist_test_base_test");  
  endtask
  
endclass
\end{lstlisting}

Next, we consider the second top-level module, \texttt{tb\_top}. This module instantiates the UVM-based Verification IP (VIP), which comprises multiple verification components, each assigned a specific role. The architecture and functionality of these components are detailed below.

\subsubsection{\textbf{vc\_mbist\_ctrl \& vc\_mbist\_mem}}

Both \texttt{vc\_mbist\_ctrl} and \texttt{vc\_mbist\_mem} are implemented as passive agents, each containing a single monitor responsible for observing MBIST IP activity. The \texttt{vc\_mbist\_ctrl} component monitors key MBIST controller signals, including \texttt{ALGO\_SELECT}, \texttt{OPSET\_SELECT}, \texttt{BIST\_GO}, and \texttt{BIST\_DONE}, which characterize the control flow of the MBIST operation. In parallel, the \texttt{vc\_mbist\_mem} component observes memory interface signals such as \texttt{CSB}, \texttt{ADDR}, \texttt{DATA\_IN}, \texttt{DATA\_OUT}, \texttt{RWE}, and \texttt{CLK}, capturing the interaction between the controller and the memory under test. The corresponding signal descriptions are summarized in Table~\ref{tab:mbist_signal_description}. Both components convert the sampled signal activity into transaction-level representations and forward them to the scoreboard and coverage collector within \texttt{vc\_mbist\_mem\_sb} for functional checking and coverage sampling.

\renewcommand{\arraystretch}{1.4}
\begin{table}[h]
\centering
\caption{MBIST Controller and Memory Signal Description}
\label{tab:mbist_signal_description}
\begin{tabular}{|l|l|p{8cm}|}
\hline
\multicolumn{1}{|c|}{\textbf{Component}} & 
\multicolumn{1}{c|}{\textbf{Signal}} & 
\multicolumn{1}{c|}{\textbf{Description}} \\ \hline

\multirow{4}{*}{vc\_mbist\_ctrl}
 & ALGO\_SELECT & Selects the MBIST algorithm to be executed (e.g., March tests). \\ \cline{2-3}
 & OPSET\_SELECT & Specifies the operation set or configuration for the selected algorithm. \\ \cline{2-3}
 & BIST\_GO & Start signal that triggers the MBIST execution. \\ \cline{2-3}
 & BIST\_DONE & Indicates completion of the MBIST execution. \\ \hline

\multirow{6}{*}{vc\_mbist\_mem}
 & CSB & Chip select bar; an active-low signal enabling the memory access. \\ \cline{2-3}
 & ADDR & Address bus used to access memory locations. \\ \cline{2-3}
 & DATA\_IN & Input data bus carrying write data to the memory. \\ \cline{2-3}
 & DATA\_OUT & Output data bus providing read data from the memory. \\ \cline{2-3}
 & RWE & Read/Write Enable signal indicating the operation type (read or write). \\ \cline{2-3}
 & CLK & Clock signal synchronizing memory operations. \\ \hline

\end{tabular}
\end{table}

\subsubsection{\textbf{vc\_mbist\_mem\_sb}} 

The \texttt{vc\_mbist\_mem\_sb} component receives transaction-level data from both \texttt{vc\_mbist\_ctrl} and \texttt{vc\_mbist\_mem} monitors and performs both functional verification and coverage analysis. In this way, it serves as the main component for addressing the remaining verification gaps in the original Tessent MemoryBIST flow. 

For functional verification, the scoreboard addresses the lack of cycle-accurate checking by triggering a corresponding golden reference model upon detecting the start of an MBIST algorithm from controller transactions. From the controller transaction stream, the selected algorithm and operation set are identified. Based on this information, the golden model generates an ordered sequence of expected memory operations, including access type, target address, and expected data pattern. The scoreboard then compares the observed transactions from \texttt{vc\_mbist\_mem} against the predicted behavior from the golden model in a cycle-accurate manner at the memory interface. This enables precise verification of MBIST execution beyond simple pass/fail evaluation and directly closes the cycle-accurate checking gap. 

Equally important, the golden reference models are developed independently of the Tessent flow. By separating the checking mechanism from the pattern-generation flow, the proposed approach reduces shared assumptions between stimulus generation and result checking, thereby addressing the lack of independent verification. As a result, the functional checking process provides stronger evidence of verification correctness. 

In addition to functional checking, \texttt{vc\_mbist\_mem\_sb} also addresses the coverage gap in the original flow through an integrated Coverage Collector. Functional coverage is sampled from the transaction streams received from the controller and memory monitors. Upon completion of an MBIST algorithm, the corresponding controller transaction defines the sampling window for coverage collection. Within this window, all associated memory transactions are grouped to characterize the exercised behavior. The primary covergroup captures the relationship between algorithm type and key memory access attributes, including address ranges, data patterns, read/write direction, and operating frequency. Consequently, the framework does not merely confirm that a test pattern has executed, but also measures whether the intended memory behavior has been sufficiently exercised. 

At the end of simulation, a coverage report is generated for each test pattern, providing clear and measurable evidence of verification completeness. Therefore, by combining an independent cycle-accurate scoreboard with coverage-driven analysis, \texttt{vc\_mbist\_mem\_sb} closes the key gaps in correctness, independence, and completeness in the original Tessent MemoryBIST verification flow.

\subsection{Configuration-driven VIP for Scalability}

\begin{figure}[H]
    \centering
    \includegraphics[width=0.8\linewidth]{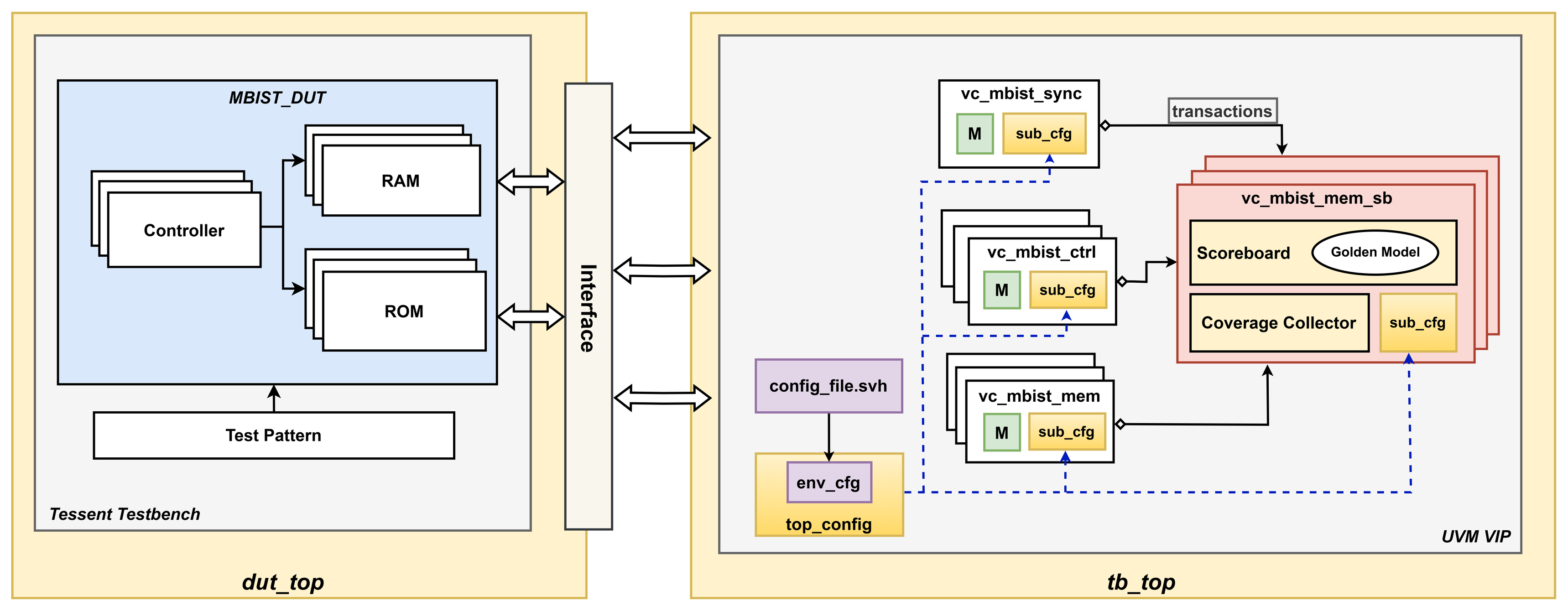}
    \caption{Centralized Configuration Object (env\_cfg) for scalable UVM VIP architecture}
    \label{fig:scale}
\end{figure}

While verification correctness, completeness, and independence are essential, long-term verification efficiency also depends on whether the UVM VIP can scale with the increasing complexity of the MBIST IP. Scalability is therefore established as a key architectural objective of the proposed VIP. To achieve this objective, as shown in Fig.~\ref{fig:scale}, the proposed VIP adopts a Centralized Configuration Object (CCO), represented by \texttt{env\_cfg}, as the unified storage point for resolved MBIST-related configuration information. As a result, each verification component derives its behavior from a consistent configuration source instead of relying on hard-coded parameters or locally duplicated settings.

This architecture also separates configuration specification from configuration storage. The \texttt{config\_file.svh} file specifies the user-defined MBIST configuration, including the controller-memory organization, the expected algorithm list, and the expected clock-frequency list for each memory. In contrast, \texttt{env\_cfg} stores the processed configuration in a structured object-oriented form that can be consumed by UVM components during simulation. This separation localizes configuration updates at the specification layer while preserving the reusability of the underlying verification components.

The following code snapshots further illustrate how the centralized configuration mechanism is implemented in the UVM hierarchy, starting from the creation of the CCO at the top-level configuration layer and followed by its propagation to lower-level verification components.

The CCO is encapsulated within a higher-level configuration object, as shown in Listing~\ref{lst:CCO Passed to Top-environment}. The \texttt{top\_config} class serves as the global configuration container and ensures that a single \texttt{vc\_env\_config} instance is created for the entire verification environment. During the test \texttt{build\_phase}, this top-level configuration object is constructed and placed into the \texttt{uvm\_config\_db}, making it accessible to the top-level environment (\texttt{top\_env}). This establishes a centralized and consistent mechanism for distributing configuration information throughout the verification hierarchy.

\begin{lstlisting}[caption={CCO Initialization and Propagation to the Top-Level Environment},  label={lst:CCO Passed to Top-environment}, captionpos=b]
class top_config extends uvm_object;
  vc_env_config env_cfg;
  function new( string name = "top_config" );
    super.new(name);
    env_cfg = vc_env_config::type_id::create("env_cfg");
  endfunction
endclass

class tb_mbist_test_base_test extends uvm_test;
  top_config cfg; 
  top_env    tb_env;
  
  virtual function void build_phase(uvm_phase phase);
    super.build_phase(phase);
    cfg  = top_config::type_id::create("cfg"); 
    // Sets top_config (which contains vc_env_config) to the config DB targeting "tb_env" 
    uvm_config_db #(top_config)::set(this, "tb_env", "cfg", cfg);  
    tb_env = top_env::type_id::create("tb_env", this);            
  endfunction
endclass
\end{lstlisting}

At the top-environment level, the global configuration is retrieved and then propagated to individual sub-environments in a controlled and modular manner. As illustrated in Listing~\ref{lst:CCO Passed from Top-environment to Sub-environments}, \texttt{top\_env} first obtains the \texttt{top\_config} object from the configuration database. It then passes dedicated sub-configuration objects to each verification sub-environment (e.g., memory, controller, and scoreboard environments) through the \texttt{uvm\_config\_db}. This hierarchical distribution preserves separation of concerns: each sub-environment receives only the configuration relevant to its function, while overall consistency is maintained through the shared top-level configuration structure.

Crucially, all sub-configurations reference the same \texttt{vc\_env\_config} instance. Instead of duplicating configuration data, each sub-environment accesses the shared CCO through its local configuration handle. This ensures configuration consistency across all verification components, prevents divergence between sub-environments, reduces memory overhead, and simplifies maintenance, since any update to the centralized environment configuration is immediately visible to all consumers through the shared object reference.

Finally, consumer components, such as the memory scoreboard environment, use the shared configuration data directly to determine their structure and behavior. For example, parameters such as \texttt{number\_controllers} and \texttt{number\_memories\allowbreak\_each\allowbreak\_ctrl}, automatically derived in \texttt{vc\_env\_config}, define how many internal components, agents, or verification threads must be instantiated. This allows the VIP to scale automatically with the structural complexity of the MBIST design without requiring changes to the verification component implementations.

\begin{lstlisting}[caption={CCO Passed from Top-environment to Sub-environments (Consumers)}, label={lst:CCO Passed from Top-environment to Sub-environments}, captionpos=b]
class top_env extends uvm_env;
  virtual function void build_phase(uvm_phase phase);
    super.build_phase(phase);
    
    // Get top_config from config DB 
    if(!uvm_config_db #(top_config)::get(this, "", "cfg", cfg))  
    // Pass each sub-config to its own sub-env via uvm_config_db 
    uvm_config_db #(vc_mbist_mem_config)::set(this, "vc_mbist_mem_env", "cfg", cfg.vc_mbist_mem_config);
    uvm_config_db #(vc_mbist_ctrl_config)::set(this, "vc_mbist_ctrl_env", "cfg", cfg.vc_mbist_ctrl_config);
    uvm_config_db #(vc_mbist_mem_sb_config)::set(this, "vc_mbist_mem_sb_env", "cfg", cfg.vc_mbist_mem_sb_config);
    // Share single env_cfg reference from top-level config to all sub-configs
    // so every consumer points to the same vc_env_config instance
    cfg.vc_mbist_mem_config.env_cfg    = cfg.env_cfg;
    cfg.vc_mbist_ctrl_config.env_cfg   = cfg.env_cfg;
    cfg.vc_mbist_mem_sb_config.env_cfg = cfg.env_cfg;
  endfunction
endclass

//Consumers example
class vc_mbist_mem_sb_env extends uvm_env;

  virtual function void build_phase(uvm_phase phase);
    super.build_phase(phase);
    cfg.env_cfg.number_controllers;        // To use configuration information
    cfg.env_cfg.number_memories_each_ctrl; // from env_cfg inside consumers 
  endfunction
endclass
\end{lstlisting}

Overall, the combination of centralized configuration storage, automatic derivation of structural parameters, hierarchical distribution, and shared-reference access provides a robust and extensible foundation for scalability. It enables the same VIP to support a wide range of MBIST configurations with minimal redevelopment effort while preserving consistency and long-term maintainability.

\subsection{Automation}
\begin{figure}[H]
    \centering
    \includegraphics[width=1\linewidth]{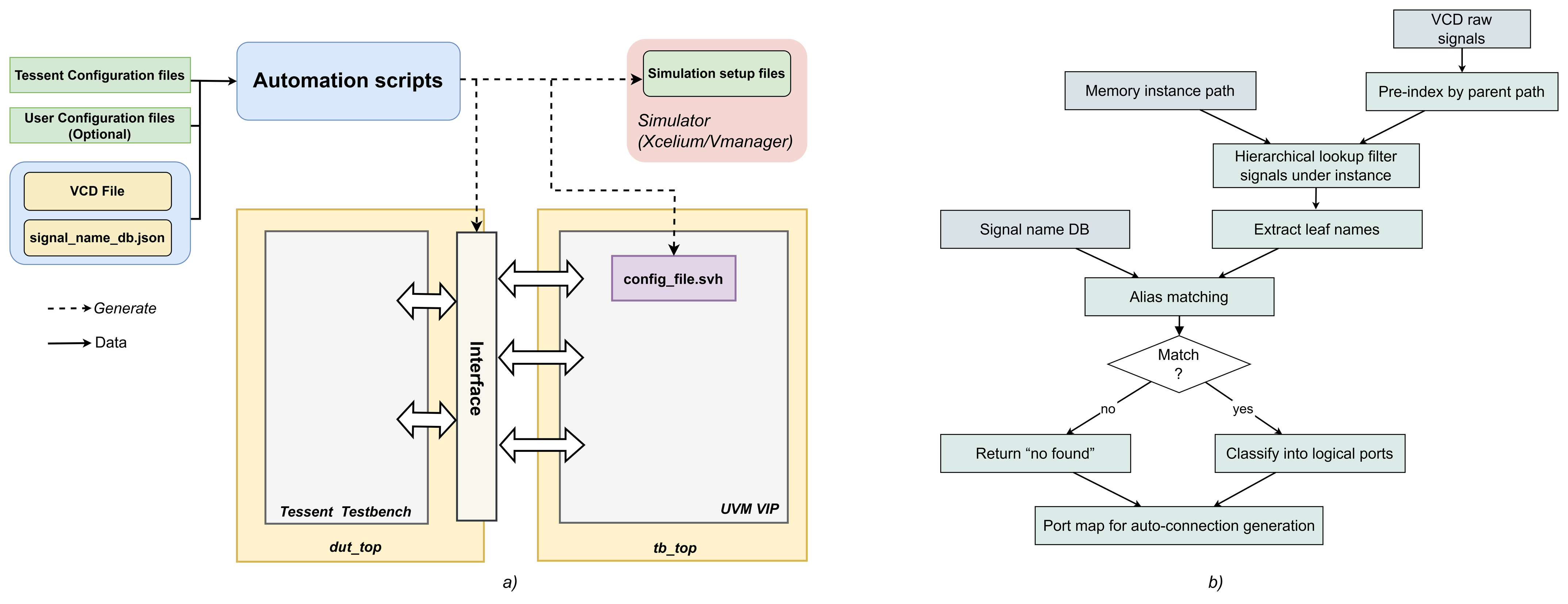}
    \caption{Automation Framework: (a) Automation Flow, (b) Hierarchical Index Lookup and Alias Matching}
    \label{fig:data_flow}
\end{figure}

Although the VIP is configuration-driven, practical reuse is still limited if users must manually maintain configuration data, connect \texttt{dut\_top} to \texttt{tb\_top}, and prepare the simulation environment. This effort increases with design complexity, especially when configuration parameters must be updated after each design change and large numbers of controller and memory signals must be mapped to the corresponding verification components. To reduce this manual effort, the automation flow in Fig.~\ref{fig:data_flow}(a) was developed.

The flow generates three main artifacts. The first is the verification configuration file, \texttt{config\_file.svh}. The second is a set of simulation setup files required by the target verification tools; because these files are tool and environment dependent, they are not discussed in detail in this paper. The third is the generated connectivity between \texttt{dut\_top} and \texttt{tb\_top}, which maps controller and memory interfaces to their corresponding VIP components.

The \texttt{config\_file.svh} file is generated from Tessent configuration files and, optionally, from user-defined configuration files. The Tessent configuration files are available after DFT insertion and provide a convenient source for automation. User-defined configuration files are supported to enable more independent verification, since the configuration data directly affects the coverage model used by the Coverage Collector. This creates a trade-off: using only DFT-derived configuration data minimizes manual effort, but requires careful coverage analysis, because 100\% reported coverage may only indicate consistency with the generated configuration rather than closure against an independently defined verification intent. In contrast, user-defined configuration data can reduce this risk at the cost of additional manual input.

The main challenge in automating interface connectivity is resolving signal paths in designs with multiple memories and controllers. Although the hierarchy can be complex, memory and controller instances often follow repetitive structural patterns that can be exploited by automation. However, Tessent configuration files describe the design only at the component level and do not provide the full hierarchical signal paths required for direct signal binding. To address this gap, a simulation-generated \gls{VCD} file is used as an additional source of instance-level and signal-level information, because it contains the dumped signals together with their hierarchical paths.

A \textit{VCD-scanning engine} was implemented using \textit{Hierarchical Index Lookup with Alias Matching}, as shown in Fig.~\ref{fig:data_flow}(b). The engine first groups raw \gls{VCD} signals by the hierarchy path of their containing instances, and then extracts the signals that fall under each memory instance path. It extracts the leaf signal name from each selected path and compares it with a signal name database using predefined alias patterns. For example, \texttt{addr}, \texttt{address}, and \texttt{TA} can be considered as the same logical address port, allowing the flow to handle vendor-specific memory naming conventions. Matched signals are classified into logical ports and added to the generated port map, while unmatched signals are reported as unresolved with explicit comments for engineer review.

The proposed automation flow reduces manual effort by generating verification configuration data, simulation setup files, and connectivity between \texttt{dut\_top} and \texttt{tb\_top}. This enables the proposed framework to scale more practically and be reused more efficiently across designs with different levels of complexity.

\section{Results \& Discussion} \label{results}

\subsection{Results}

The proposed framework was evaluated on three production MBIST projects, covering a range of design sizes and integration styles. Across these projects, the evaluated designs ranged from 5 to 150 memories and covered approximately 30 memory types and 20 test algorithms, including both standard and internally developed algorithms. This breadth demonstrates the flexibility and extensibility of the framework.

\begin{figure}[H]
  \centering
  \begin{minipage}[c]{0.53\linewidth}
    \centering
    \scriptsize
    \setlength{\tabcolsep}{3pt}
    \renewcommand{\arraystretch}{1.25}
    \begin{tabularx}{\linewidth}{|c|c|c|Y|}
      \hline
      \textbf{Project} & \textbf{Ctrl.} & \textbf{Mem.} & \textbf{Deployment model} \\
      \hline
      P1a--P1e & 1/IP & 5--6/IP & Multiple MBIST IPs; each verified separately \\
      \hline
      P2 & 2 & 10 & Single MBIST IP; verified once at IP level \\
      \hline
      P3 & 5 & 150 & Large single MBIST IP; verified once at IP level \\
      \hline
    \end{tabularx}

    \vspace{1mm}
    \parbox{\linewidth}{
      \centering
      \scriptsize\textit{Note: Project~1 is split into subcases P1a--P1e.}\\
      \scriptsize\textit{Across all evaluated projects, approximately 30 memory types and 20 algorithms were covered.}
    }
  \end{minipage}
  \hfill
  \begin{minipage}[c]{0.43\linewidth}
    \centering
    \includegraphics[width=\linewidth]{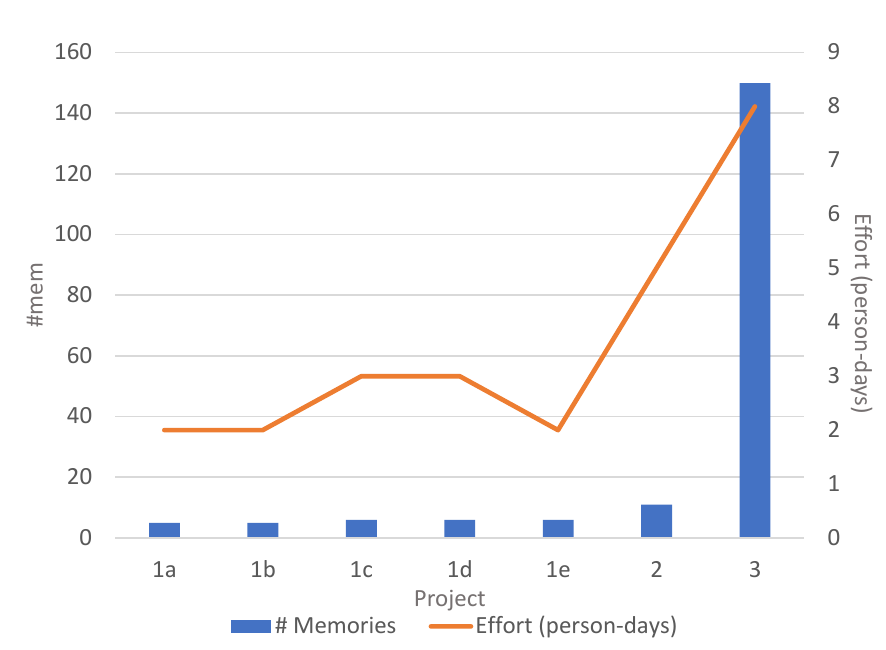}
  \end{minipage}
  \caption{Evaluation Summary and Adoption Effort from Post-DFT Insertion to Verification Sign-Off}
  \label{fig:evaluation_summary}
\end{figure}

To assess practical efficiency, the engineering effort from post-DFT insertion to verification sign-off was measured for each project, as summarized in Fig.~\ref{fig:evaluation_summary}. The results show that the framework required only about 2 to 3 person-days for the smaller deployments, while the effort increased to about 8 person-days for the largest design with 150 memories. Overall, the data indicate that adoption effort scales primarily with integration complexity and memory count, while the framework remains practical across different project sizes.

Verification sign-off in this evaluation required both functional correctness and coverage completeness. Functional correctness was determined by the absence of cycle-accurate mismatches reported by the scoreboard, while coverage completeness was assessed from the generated coverage reports by checking whether the expected memories, controller-memory mappings, MBIST algorithms, address ranges, read/write sequences, data backgrounds, and configured operating modes were observed. This allowed the evaluation to distinguish a simple end-of-test pass from evidence that the intended MBIST behavior had been exercised at the memory-interface level.

The checking and coverage results also helped expose two main categories of issues across the evaluated projects.

\begin{itemize} 
    \item \textbf{Incorrect algorithm assumptions}: These bugs typically originate from incomplete specifications, which may lead to incorrect implementation assumptions about the intended algorithmic behavior. They can manifest as mismatches in address traversal, read/write sequencing, or data patterns. In the default Tessent MemoryBIST flow, such issues may propagate into both the generated design and its verification environment, creating false-pass results that can escape block-level detection and remain difficult to diagnose during SoC integration. The proposed framework detects these issues through a cycle-accurate scoreboard driven by an independently developed golden reference model, allowing behavioral mismatches to be exposed early and reliably.
    
    \item \textbf{Controller-to-memory mapping errors}: This category covers incorrect or missing mappings between MBIST controllers and their target memories. Incorrect mappings may cause memories to be unexpectedly grouped or assigned to the wrong controller, whereas missing mappings may leave memories outside the MBIST topology entirely, preventing them from being exercised by the MBIST algorithm. In the default Tessent MemoryBIST flow, such errors may propagate into both the design and verification environments, leading to false-pass behavior. The proposed framework exposes these issues through coverage results, where unexpected memory grouping, incorrect controller association, or the absence of MBIST algorithm coverage for certain memories indicates inconsistencies in the controller-to-memory integration.
\end{itemize}
    
\subsection{Discussion}

Although the benefits of the proposed framework have been clearly demonstrated in the previous sections, convincing stakeholders to adopt it as a standard step after DFT insertion remains challenging. This hesitation is primarily driven by concerns regarding additional verification effort, particularly under tight project schedules, where teams may prefer to accept residual risks rather than introduce further overhead.

To provide a more practical perspective, this section presents a transparent assessment of the costs associated with deploying the proposed framework. By explicitly analyzing different cost dimensions, we aim to enable practitioners to make informed decisions regarding its adoption in real-world verification flows.

The first aspect to consider is the total overhead of adopting this framework. This includes executing the automation flow, addressing updates, resolving design or specification discrepancies identified by the framework, and performing final sign-off. This overhead is partially reflected in the \textit{Results} section. In practice, less than one additional person-week of effort is a reasonable estimate to enable a shift-left verification approach. Based on this observation, we recommend that teams plan for this integration effort early in the project lifecycle rather than treating it as an ad hoc activity. Introducing the framework late in the development cycle, particularly during critical phases, often leads to risk acceptance instead of proper verification closure.

The second aspect involves the maintenance effort required for the golden reference model, particularly when new MBIST algorithms are introduced. Ensuring that the reference model remains consistent with evolving algorithm specifications is a nontrivial task. To mitigate this challenge, a practical approach is to develop a pre-verified library of commonly used algorithms, thereby reducing ongoing maintenance effort and improving reuse across projects.

Another important trade-off is the level of independence provided by the framework. The separately developed golden reference model provides independence at the checking layer. However, the degree of independence in coverage interpretation depends on how the verification configuration is defined: using Tessent configuration files reduces setup effort but mainly checks consistency against the generated configuration, whereas user-defined inputs provide stronger verification-intent independence at the cost of additional manual effort.

\begin{figure}[H]
  \centering
  \begin{minipage}[c]{0.45\linewidth}
    \centering
    \includegraphics[width=\linewidth]{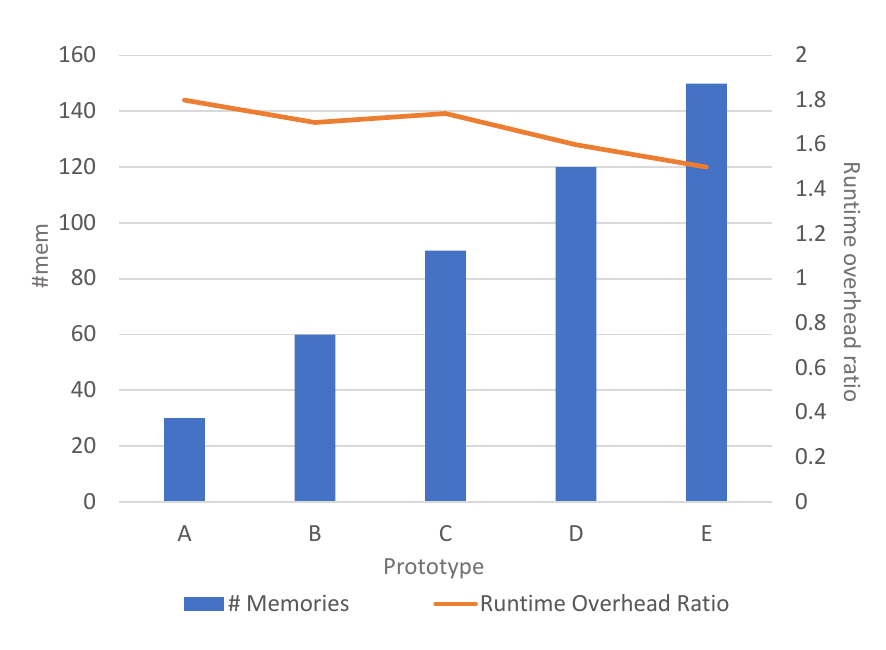}
  \end{minipage}\hspace{0.04\linewidth}
  \begin{minipage}[c]{0.32\linewidth}
    \centering
    \small
    \begin{equation}
      \text{Runtime Overhead Ratio}=\frac{T_{\text{Tessent+UVM}}}{T_{\text{Tessent}}}
      \label{eq:Runtime_ratio}
    \end{equation}
  \end{minipage}
  \caption{Runtime overhead comparison across design scales}
  \label{fig:runtime}
\end{figure}

The third aspect concerns the additional simulation runtime introduced by the proposed UVM VIP, which may affect usability. To quantify this overhead, simulation runtime was compared between Tessent-generated testbenches with and without the proposed UVM VIP. The results are summarized in Fig.~\ref{fig:runtime}, and the runtime overhead is defined by Eq.~\eqref{eq:Runtime_ratio}.

The results show that design scale, represented by the number of memory instances, increases from Prototype~A to Prototype~E, ranging from approximately 30 to 150 instances. Meanwhile, the runtime overhead remains moderate and shows a slight downward trend, decreasing from about 1.8$\times$ for smaller designs to around 1.5$\times$ for larger designs.

This behavior suggests that, although integrating the UVM VIP introduces additional simulation cost, the relative overhead decreases as the design scales. In smaller designs, the fixed VIP infrastructure contributes a larger fraction of the total runtime, leading to higher overhead ratios. As the baseline Tessent simulation workload grows with design complexity, the relative VIP overhead decreases. Overall, the framework is particularly cost-effective for medium-to-large-scale designs, while the overhead for smaller designs remains acceptable in view of the improved coverage and reduced risk of defect escapes.

Taken together, the aspects discussed above are the key criteria for evaluating the proposed framework and its trade-offs. Although it introduces additional costs such as integration effort, reference model maintenance, and simulation overhead, these are justified by the verification benefits. The framework overcomes major limitations of default verification flow, including the lack of independent and cycle-accurate verification and insufficient coverage evidence. It also enables earlier defect detection, reducing the risk of bug escapes to the SoC level. Given the high level of automation in the overall flow, the framework is a practical and effective solution and should be adopted as a standard step after DFT insertion.

\section{Conclusions} \label{conclusions}

In conclusion, despite certain limitations, the proposed framework addresses critical gaps in the default Tessent verification flow, including the lack of independent verification, cycle-accurate checking, and evidence of verification completeness. By leveraging a configuration-driven hierarchy and an automated generation flow, the framework enables systematic reuse across different MBIST projects. Furthermore, it supports a shift-left approach by allowing MBIST IP to be verified immediately after DFT insertion. This early verification step improves verification confidence and reduces the risk of late-stage debug effort.

\par\vspace{-0.3em}
\begin{center} \textasteriskcentered\quad\textasteriskcentered\quad\textasteriskcentered 
\end{center} 
\vspace{-0.3em}
\noindent\textit{\textbf{Acknowledgment:} The authors would like to thank Shao Zhaojun, Lead Principal DFT Engineer at Infineon Technologies, for providing the requirements for automotive MCU development that motivated this work.}

\vspace{-0.5em}
\printbibliography[heading=bibintoc]

\end{document}